%% file: main.tex
\documentclass[numbered,strc]{ivt-style/standard}
\RequirePackage[capitalize]{cleveref}
\usepackage{amssymb, amsmath, amsthm, lineno, siunitx, svg}
\usepackage{mathtools, hyperref, graphicx, xfrac, lmodern}

\title{Unified Open-Source Framework for Macroscopic Traffic Flow Modelling on Highway Networks}
\papertype{STRC Conference Paper 2026}
\headingstitle{Open-Source Macroscopic Traffic Flow Modelling Framework}

\author{
  Julius Schlapbach \\
  Traffic Engineering Group, Institute for Transport Planning and Systems \\
  ETH Zurich \\
  \texttt{juliussc@ethz.ch}
  \and
  Michail A. Makridis \\
  Traffic Engineering Group, Institute for Transport Planning and Systems \\
  ETH Zurich \\
  \texttt{mmakridis@ethz.ch}
  \and
  Anastasios Kouvelas \\
  Traffic Engineering Group, Institute for Transport Planning and Systems \\
  ETH Zurich \\
  \texttt{kouvelas@ethz.ch}
}

\reportdate{\today}

\abstract{
Congestion on highway networks entails substantial societal costs in terms of travel time, safety, and emissions, rendering an accurate mathematical description of the underlying spatio-temporal dynamics essential for the development of effective mitigation strategies. Macroscopic flow models address this need by treating traffic as a compressible fluid governed by aggregate state variables. As a result of their low computational complexity and applicability to large-scale scenarios with long time horizons, they are widely employed in traffic analysis and the design of control strategies such as ramp metering and variable speed limits. Despite the large number of contributions in model calibration, validation, and benchmarking, open-source implementations that make multiple macroscopic traffic flow models consistently available on a unified network structure, enabling their systematic comparison under identical conditions, remain scarce. To this end, this paper presents \texttt{traffic-flow-models}\footnote{Code repository: \url{https://github.com/sjschlapbach/traffic_flow_models}}, a modular Python library available as a pip-installable package, implementing both the first-order Cell Transmission Model (CTM) and the second-order METANET model on a common network representation, as well as consistent interfaces for demand definition and calibration. Furthermore, flexible control interfaces enable the integration of custom rule-based ramp metering approaches, with ALINEA and METALINE provided as reference implementations for local and coordinated control, respectively.
}

\keywords{Macroscopic Traffic Flow Models; Cell Transmission Model; METANET; Ramp Metering Control; Highway Network Simulation}

\begin{document}
\maketitle


\newpage
\input{chapters/introduction}

\input{chapters/methodology}

\input{chapters/results}

\input{chapters/conclusion}

\nolinenumbers
\bibliography{references}
\clearpage
\clearpage
\end{document}

%% file: chapters/introduction.tex
\section{Introduction}

Highway networks represent a critical component of road infrastructure, enabling the high-volume and high-speed movement of people and freight over long distances. Their susceptibility to significant performance degradation when operating beyond the critical traffic density associated with maximum throughput has been empirically described as capacity drop~\citep{1991HallFreewayCapacityDrop, 2004ZhangCapacityDropEmpirical}. The resulting underutilisation and associated delays generate substantial economic costs in the form of longer travel times, increased fuel consumption, and related externalities~\citep{2003PapageorgiouTrafficModellingNeed, 2020AfrinTransportationDelays}. Additionally, congestion effects tend to propagate upstream in a manner consistent with kinematic wave theory~\citep{1955LighthillLWR2, 1956RichardsLWR3}, potentially causing spillback beyond the highway corridor and onto adjacent urban road networks. The development of effective countermeasures for these phenomena, including ramp metering~\citep{2019ZhaoReviewRampMetering, 2005HegyiRampMeteringVSL} and variable speed limits~\citep{1990SmuldersVSL}, therefore requires an accurate characterisation of the spatio-temporal dynamics of traffic flow. \par

Traffic models differ fundamentally in the level of detail at which they represent vehicular movement. Microscopic simulators such as SUMO~\citep{2018LopezSUMO}, VISSIM~\citep{2010FellendorfVISSIM}, or Aimsun~\citep{ReferenceAimsun} track the state of each vehicle, capturing car-following dynamics, lane-changing behaviour, and stochastic driver interactions with high fidelity. Macroscopic models, by contrast, combine individual vehicles into continuum quantities following conservation laws analogous to those of compressible fluid dynamics, representing the traffic state through three aggregate variables: flow (vehicles per time), density (vehicles per distance and lane), and mean speed (distance per time). While microscopic simulators are essential for detailed operational analyses of local traffic phenomena, their computational complexity scales with the number of vehicles, making them unsuitable for large-scale and long-duration scenarios, real-time optimisation, and systematic network-level control. Through collective modelling, macroscopic representations bypass this limitation and operate orders of magnitude faster~\citep{1998PapageorgiouJustificationMacroModels}. Moreover, their state variables map directly to measurements obtained from inductive loop detectors or radar sensors, facilitating data assimilation and model calibration~\citep{2005WangMacroCalibration}. Finally, the deterministic, closed-form structure of macroscopic models renders them amenable to gradient-based optimisation and model predictive control frameworks, which favour (piecewise) differentiable system representations~\citep{2004HegyiMetanet, 2004KotsialosOptimalControlMacroNetwork}. \par

Lighthill–Whitham–Richards (LWR) theory~\citep{1955LighthillLWR1, 1955LighthillLWR2, 1956RichardsLWR3} describes macroscopic traffic flow by coupling the conservation law from fluid dynamics with an equilibrium flow-density relationship, commonly referred to as the fundamental diagram. Particularly well suited for the description of highway traffic with uninterrupted and unidirectional vehicle flows, the LWR equations were discretised into the Cell Transmission Model (CTM)~\citep{1994DaganzoCTM}, a first-order model that partitions links into cells and advances vehicles in discrete time steps. Flow between adjacent cells is governed by the maximum outflow from the upstream cell (demand) and the available space in the downstream cell (supply), reproducing the downstream propagation of disturbances under free-flow conditions and the upstream propagation of shockwaves under congestion. Its simple structure and physical consistency have established CTM in both research and practice. However, a fundamental limitation of first-order models is the assumption that vehicles instantaneously attain the equilibrium mean speed prescribed by the fundamental diagram, without capturing transient and behavioural effects that influence speed dynamics, such as capacity drop or hysteresis. The second-order model METANET~\citep{1990PapageorgiouMETANET, 1990MessmerMETANET} addresses this by including an explicit dynamic equation for the mean speed in each cell, accounting for drivers' anticipation of downstream traffic conditions, speed relaxation towards the density-dependent equilibrium value, as well as merging effects at on-ramps and deceleration ahead of lane drops. In contrast to the triangular fundamental diagram relation employed by CTM, METANET calculates the equilibrium mean speed as an exponential function of density, providing greater flexibility when fitting real-world observations. Both models have been extensively calibrated and validated against field data~\citep{2014SpiliopoulouValidationOfframps} and form the basis of numerous model-based traffic control approaches~\citep{2005HegyiRampMeteringVSL, 2004KotsialosOptimalControlMacroNetwork}. \par


In their original formulation, the models were intended for the mathematical description of traffic flow along a single motorway corridor, possibly including on- and off-ramps, as well as lane drops. To extend their applicability to entire highway systems, separate network-level extensions were proposed for both CTM~\citep{1995DaganzoCTMNetwork} and METANET~\citep{2002KotsialosMETANETNetwork}. Similarly to the structurally simpler link transmission model~\citep{2005YpermanLinkTransmissionModel}, merge and diverge points and other inhomogeneities between links can be represented through node models, while the dynamics on individual links continue to follow the macroscopic traffic flow equations. The main requirements imposed on the connecting components are vehicle conservation across nodes, the satisfaction of demand and supply constraints, and consistency with exogenously specified turning rates towards different downstream links~\citep{2011TampereNodeTransitionModels}. Additionally, since basic node models only determine the flows exchanged between links, which is sufficient for first-order models, network representations of METANET require the introduction of virtual upstream mean speeds and downstream densities at nodes to provide the necessary boundary conditions for the updates of the first and last cells of each link, respectively. \par

Congestion on highways due to excessive demand is commonly addressed through ramp metering, which regulates mainline inflows using traffic signals on on-ramps, and variable speed limits (VSL) for the homogenisation of traffic flow along the link itself~\citep{1967WattleworthRampMetering, 2004PapageorgiouOverviewTrafficControl}. A wide range of such control strategies has been proposed, spanning heuristic rule-based (feedback) ramp metering controllers (e.g.\ ALINEA~\citep{1991PapageorgiouALINEA}) and their coordinated extensions (including METALINE~\citep{1990PapageorgiouMETALINE}, HERO~\citep{2010PapamichailHERO}, and others), model-based optimal controllers~\citep{2005HegyiRampMeteringVSL, 2004KotsialosOptimalControlMacroNetwork, 2010PapamichailOptimizationCoordinatedRampMetering}, and learning-based methods~\citep{1997ZhangANNRampMetering, 2018BellettiDRLRampMetering, 2007HouIterativeLearningRampMetering}. The systematic design, tuning, and evaluation of these approaches require an accurate mathematical description of the traffic dynamics. Given that they typically operate on aggregate traffic states as opposed to individual vehicle trajectories, macroscopic traffic flow models constitute the natural choice for this purpose, in particular for real-time and network-level applications, where microscopic simulations become computationally intractable. \par

Existing benchmarking studies have evaluated various macroscopic model families against real-world detector data to investigate their ability to reproduce complex dynamic traffic phenomena~\citep{2021MohammadianBenchmarkingRealWorld, 2014SpiliopoulouValidationOfframps} and to examine different calibration schemes in large-scale motorway networks~\citep{2022WangMETANETCalibration}. Despite the large number of contributions in model calibration, validation, and macroscopic traffic simulation more broadly, the authors are not aware of any open-source implementation that offers multiple macroscopic traffic flow models for network-level simulations on a unified network structure with calibration functionalities and control interfaces readily available for researchers. To this end, this paper presents \texttt{traffic-flow-models}, a modular Python library available as a pip-installable package, implementing both the first-order CTM~\citep{1994DaganzoCTM} and the second-order METANET model~\citep{1990PapageorgiouMETANET} on a common network representation consisting of motorway links, on-ramps, off-ramps, origins, and destinations. Beyond the identical network description, both models share unified demand inputs, ensuring that their outputs are directly comparable under the same traffic conditions. Flexible control interfaces further enable the connection of custom rule-based controllers, with ALINEA~\citep{1991PapageorgiouALINEA} and METALINE~\citep{1990PapageorgiouMETALINE} provided as reference implementations for local and coordinated ramp metering, respectively.

%% file: chapters/methodology.tex
\section{Methodology}

\input{chapters/methodology/network}

\input{chapters/methodology/simulation}

\input{chapters/methodology/ctm}

\input{chapters/methodology/metanet}

\input{chapters/methodology/controllers}

\input{chapters/methodology/calibration}

%% file: chapters/methodology/network.tex
\subsection{Network Structure}
\label{sec:network_structure}

A single consistent network representation is an essential foundation for the construction of a simulation framework that supports different macroscopic traffic models. Taking into account the requirements of the more complex second-order METANET model~\citep{1990MessmerMETANET}, the approach in this work is adapted from the structure proposed in its network-level applications~\citep{2002KotsialosMETANETNetwork}. \par \bigskip

\begin{figure}[htb]
   \centering
   \includegraphics[width=0.8\textwidth]{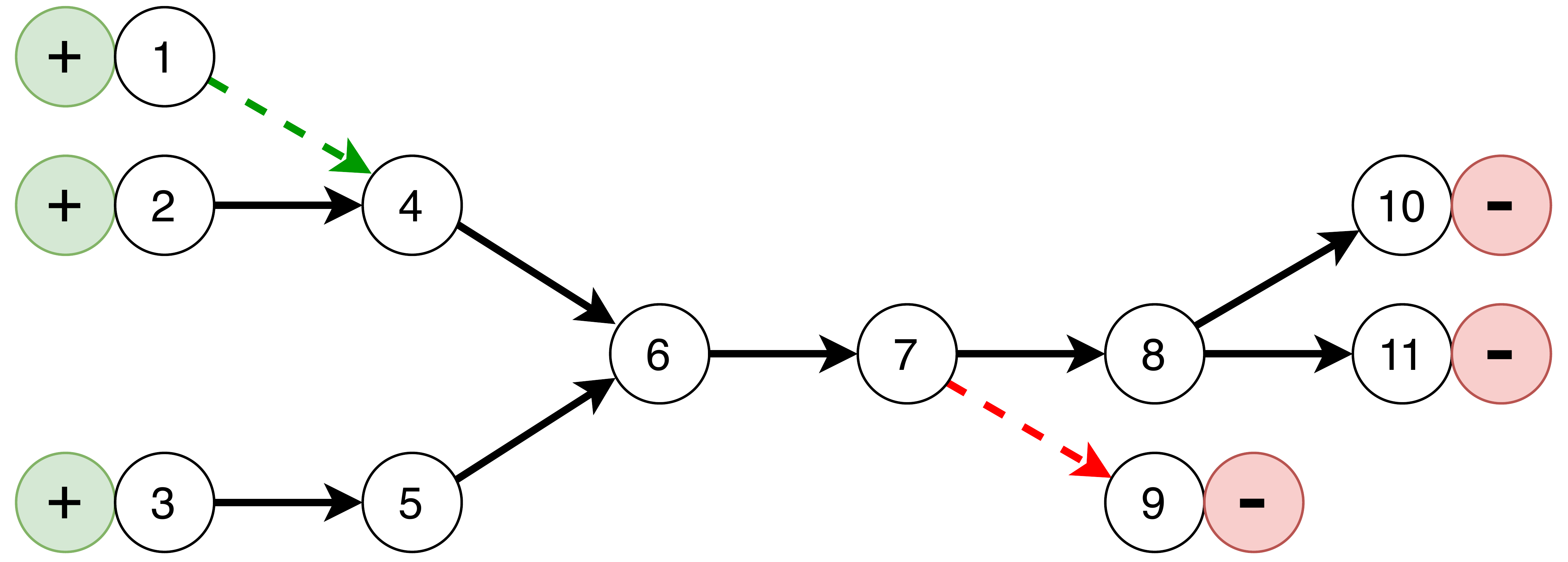}
   \caption{Example structure of a macroscopic network with all available link types. Origins (virtual sources) and destinations (virtual sinks) are illustrated as green and red circles, respectively. Green and red dashed links represent on-ramps (between nodes $1$ and $4$) and off-ramps (between nodes $7$ and $9$); all remaining nodes are connected through regular motorway links. Nodes are placed between all sequential links with inhomogeneities, such as on-ramps (node~$4$), off-ramps (node~$7$), merges (node~$6$), and diverges (node~$8$).}
   \label{fig:example_network_structure}
\end{figure}
\newpage

As illustrated in Fig.~\ref{fig:example_network_structure}, each highway network is composed of \textit{links} and \textit{nodes}. The former are subdivided further into \textit{motorway links}, \textit{on-ramps}, and \textit{off-ramps}. Incoming and outgoing traffic flows from and to urban surface roads or the highway itself beyond the considered region are abstracted through virtual \textit{origins} and \textit{destinations}, respectively. Individual motorway links are required to be homogeneous, i.e.\ without on- or off-ramps and without changes in their attributes, such as lane drops, varying free-flow speeds, or different jam densities. In case of inhomogeneities, the link must be divided into separate instances that are connected by a node. All components store an ID, while links additionally hold their physical attributes, namely their length (if applicable), the number of lanes, lane capacity, free-flow speed, and jam density, facilitating the incorporation of these properties in the state updates. \par

For a more accurate computation of the aggregate traffic states along highway stretches, longer motorway links are divided into multiple \textit{cells}, also referred to as \textit{segments} in the context of METANET applications. While the desired cell size~$L_{\text{des}}$ can be set to influence the precision of the macroscopic simulation results, the partitioning process automatically enforces the Courant–Friedrichs–Lewy (CFL) condition~\citep{1967CourantCFLCondition} in Eq.~\eqref{eq:cfl_condition}. It lower-bounds the length~$L_i^m$ of cell~$i$ on motorway link~$m$ by the product of the discrete simulation time step~$\Delta t$ and the link free-flow speed~$v_f^m$, ensuring that vehicles cannot traverse more than one cell per step.
\begin{equation}
    \label{eq:cfl_condition}
    L_i^m \geq \Delta t \cdot v_f^m, \quad \forall i, m
\end{equation}

Unless stated otherwise, the following regularity assumptions on the network structure simplify the formulation of the macroscopic model equations. All nodes connected to either an origin or a destination have exactly one incoming and one outgoing link, which applies to direct interfaces between virtual sources or sinks and a motorway link, as well as to nodes upstream of an on-ramp or downstream of an off-ramp. Origins directly connected to motorway links, as well as on-ramps and off-ramps, are treated as \textit{store-and-forward} links without modelling spillback effects due to link overflow. An optional maximum queue length parameter on on-ramps is only taken into account in the context of ramp metering control with ALINEA or METALINE (see Section~\ref{sec:controllers}). \par

For compactness, the last-cell outflow of a link is denoted by~$q_{N_m}^m(k)$ when aggregating over potentially different link types. For simpler links with a single flow value~$q_m(k)$, it is implicitly assumed that $q_{N_m}^m(k) = q_m(k)$, without distinguishing them from multi-cell motorway links. Similarly, $q_0^m(k)$ refers to the upstream inflow into a link, regardless of whether it consists of multiple cells. \par

%% file: chapters/methodology/simulation.tex
\subsection{Simulation}
\label{sec:simulation}

The evolution of the traffic states over time is described through a single model- and network-specific non-linear discrete-time update function given by~Eq.~\eqref{eq:system_update_function}, advancing the system by one simulation time step $\Delta t$. For simplicity, the common shorthand notation for discrete-time systems $\boldsymbol{x}(k) \coloneq \boldsymbol{x}(t_k)$ and $\boldsymbol{x}(k+1) \coloneq \boldsymbol{x}(t_k + \Delta t)$ is used.

\begin{equation}
    \label{eq:system_update_function}
    \boldsymbol{x}(k+1) = \boldsymbol{f} \big( \boldsymbol{x}(k), \boldsymbol{u}(k), \boldsymbol{d}(k), \boldsymbol{\theta} \big)
\end{equation}

The state $\boldsymbol{x}(k)$ contains the flow $q_{(i)}^m(k)$, density $\rho_{(i)}^m(k)$ (per lane), and speed $v_{(i)}^m(k)$ values for each motorway cell, the flows of all remaining links, and the queue lengths $N_m(k)$ on store-and-forward links. All relevant inputs, including ramp metering rates $r_m(k)$ and time-varying controller parameters, are collected in the vector $\boldsymbol{u}(k)$. The disturbance vector $\boldsymbol{d}(k)$ provides the turning rates $\beta_n^m(k)$ at diverge nodes, demand values at origins $d_m(k)$, and boundary conditions for flow and density at destinations. These represent exogenous quantities summarising properties of the traffic entering or leaving the highway network and other required time-varying information which cannot be obtained from the simulation itself. Finally, the vector of parameters~$\boldsymbol{\theta}$ contains all static parameters of the macroscopic model that may be calibrated on real-world data or microscopic simulation outputs, defining the shape of the fundamental diagram and model behaviour. \par

Initial values for the state of the network at $k = 0$ can be provided in the form of an initial state~$\boldsymbol{x}_0$. If not defined, it is assumed that no vehicles are currently within the highway network and its links are in free-flow conditions with $q_{(i)}^m(0) = 0$ on all links and cells, as well as $\rho_{(i)}^m(0) = 0$ and $v_{(i)}^m(0) = v_f^m$ for all motorway cells, while queues at the store-and-forward links are initialised as empty $N_m(0) = 0$. \par

Sections~\ref{sec:ctm_model} and~\ref{sec:metanet_model} describe in detail how the updates for each state are computed using the CTM and METANET models, corresponding to the entries of the vector-valued function $\boldsymbol{f}(\cdot)$ in Eq.~\eqref{eq:system_update_function}. Section~\ref{sec:controllers} presents the modelled control strategies for ramp metering, as well as the corresponding acceptable inputs $\boldsymbol{u}(k)$ at each time step. \par

%% file: chapters/methodology/ctm.tex
\subsection{Cell Transmission Model (CTM)}
\label{sec:ctm_model}

The Cell Transmission Model (CTM) \citep{1994DaganzoCTM} is a first-order macroscopic traffic flow model, describing the evolution of vehicle flows along a highway link through a density update function. The formulation is extended to support the network structure introduced in Section~\ref{sec:network_structure}, similar to previous generalisations~\citep{1995DaganzoCTMNetwork}. If necessary, a proportional reduction of link outflows is used to respect downstream constraints across network nodes. The equations derived in the following Sections~\ref{sec:ctm_flow_nodes} to~\ref{sec:ctm_proportional_flow_reduction} are then combined into the corresponding one-step discrete-time system update function (Eq.~\eqref{eq:system_update_function}). \par

\subsubsection{Network Node Flows}
\label{sec:ctm_flow_nodes}

Originally formulated for a single link, CTM relies on the knowledge of the upstream inflow for its state update. At the network level, this inflow~$q_0^m(k)$ into a link~$m$ equals the outflow of its upstream node towards the link. The total node inflow $Q_n(k)$ at node~$n$ is computed as the sum over all outflows~$q_{N_\mu}^\mu(k)$ of incoming links~$\mu \in \mathcal{I}_n$ according to Eq.~\eqref{eq:ctm_total_node_inflow}.

\begin{equation}
    \label{eq:ctm_total_node_inflow}
    Q_n(k) = \sum_{\mu \in \mathcal{I}_n} q_{N_{\mu}}^{\mu} (k)
\end{equation}

Using the exogenous turning rate~$\beta_n^m(k)$, i.e.\ the fraction of vehicles leaving node~$n$ towards link~$m$, the link inflow~$q_0^m(k)$ is calculated according to Eq.~\eqref{eq:ctm_link_upstream_inflow}.

\begin{equation}
    \label{eq:ctm_link_upstream_inflow}
    q_0^m(k) = \beta_n^m(k) \cdot Q_n(k)
\end{equation}

\subsubsection{Origin and On-ramp Updates}
\label{sec:ctm_origin_updates}

Origins function as traffic sources of the network and are modelled as simple store-and-forward links, keeping a virtual queue to hold vehicles that cannot be accepted by the connected motorway. Disregarding these downstream restrictions, the total demand of an origin~$o$ is given by Eq.~\eqref{eq:ctm_origin_total_demand} as a function of the exogenous demand~$d_o(k)$ and its current virtual queue length~$N_o(k)$.

\begin{equation}
    \label{eq:ctm_origin_total_demand}
    d_o^{\text{total}}(k+1) = d_o(k) + \frac{N_o(k)}{\Delta t}
\end{equation}

Since an origin is the only incoming link of its downstream node~$n$, its outflow is directly limited by the maximum node outflow~$Q_n^{\max}(k+1)$ according to Eq.~\eqref{eq:ctm_origin_outflow_reduced}, while surplus vehicles are added to the virtual queue as given by Eq.~\eqref{eq:ctm_origin_queue_update}. The maximum node outflow itself is derived in Section~\ref{sec:ctm_proportional_flow_reduction}, combined with the proportional inflow reduction that is potentially required at more complex nodes with multiple incoming links.

\begin{align}
    \label{eq:ctm_origin_outflow_reduced}
    q_o(k+1) &= \min \big\{ d_o^{\text{total}}(k+1), \ Q_n^{\max}(k+1) \big\} \\
    \label{eq:ctm_origin_queue_update}
    N_o(k+1) &= N_o(k) + \Delta t \cdot \left[ d_o(k) - q_o(k+1) \right]
\end{align}

On-ramps are also modelled as store-and-forward links, but are additionally subject to a finite capacity~$Q_c^{\text{on}}$. Analogously to origin demands, the total demand for an on-ramp~$on$ is formulated as a function of its upstream node outflow~${q_0^{\text{on}}}(k)$ and virtual queue length $N_{\text{on}}(k)$ according to Eq.~\eqref{eq:ctm_onramp_demand}.

\begin{equation}
    \label{eq:ctm_onramp_demand}
    d_{\text{on}}^{\text{total}} (k+1) = q_0^{\text{on}}(k) + \frac{N_{\text{on}}(k)}{\Delta t}
\end{equation}

The on-ramp flow and queue length state updates are then given by Eqs.~\eqref{eq:ctm_onramp_flow} and~\eqref{eq:ctm_onramp_queue_update}, with the maximum accepted flow~$q_{N_{\text{on}},\max}^{\text{on}}(k+1)$ resulting from the proportional reduction at the downstream node.

\begin{align}
    \label{eq:ctm_onramp_flow}
    q_{\text{on}}(k+1) &= \min \big\{ Q_c^{\text{on}}, \ d_{\text{on}}^{\text{total}}(k+1), \ q_{N_{\text{on}},\max}^{\text{on}}(k+1) \big\} \\
    \label{eq:ctm_onramp_queue_update}
    N_{\text{on}}(k+1) &= N_{\text{on}}(k) + \Delta t \cdot \left[ q_0^{\text{on}}(k) - q_{\text{on}}(k+1) \right]
\end{align}

To avoid duplicate virtual queue length definitions, origins connected to on-ramps are never subject to outflow restrictions ($Q_n^{\max}(k+1) = \infty$) and potential excess demand is stored in the virtual queue of the on-ramp. \par

\subsubsection{Motorway Link Updates}
\label{sec:ctm_motorway_link_updates}

For a motorway link $m$, the next-step flows $q_i^m (k+1)$, densities ${\rho_i^m (k+1)}$, and speeds $v_i^m (k+1)$ of all $N_m$ cells are calculated based on the current states and the upstream node outflow~$q_0^m(k)$ towards this link. Using the first-order model equation, the next-step density value for cell $i \in \{ 1, \dots, N_m \}$ can be obtained according to Eq.~\eqref{eq:ctm_density_update}.

\begin{equation}
    \label{eq:ctm_density_update}
    \rho_i^m (k+1) = \rho_i^m (k) + \frac{\Delta t}{L_i^m \lambda_m} \cdot \left[ q_{i-1}^m(k) - q_i^m(k) \right]
\end{equation}

Assuming knowledge of both the next-step flow and density values, the fundamental relation between the aggregate traffic flow quantities allows for the direct calculation of the mean vehicle speed in this cell as given by Eq.~\eqref{eq:fundamental_relation}.

\begin{equation}
    \label{eq:fundamental_relation}
    v_i^m(k+1) = 
    \begin{cases}
        \dfrac{q_i^m(k+1)}{\lambda_m \rho_i^m(k+1)}, \quad &\rho_i^m(k+1) > 0 \vspace{0.5em} \\
        v_f^m, \quad &\text{otherwise}
    \end{cases}
\end{equation}

However, the system of equations consisting of the first-order model equation for the density (Eq.~\eqref{eq:ctm_density_update}) and the fundamental relation between flow, density, and speed (Eq.~\eqref{eq:fundamental_relation}) is underdetermined. To guarantee the uniqueness of the solution, the remaining degree of freedom needs to be constrained by an additional relation. Following the demand–supply principle of CTM, the outflow of a cell $i \in \{ 1, \dots, N_m-1 \}$ is therefore updated according to Eq.~\eqref{eq:ctm_flow_update} as the minimum of the link capacity $Q_c^m$, the demand for flow (second term), and the downstream supply of space (third term).

\begin{equation}
    \label{eq:ctm_flow_update}
    q_i^m(k+1) = \min \left\{ Q_c^m , \ \lambda_m v_f^m \rho_i^m (k+1), \ w_m \cdot \left[ \rho_{\text{jam}}^m - \rho_{i+1}^m(k+1) \right] \right\}
\end{equation}

With the demand term being the limiting factor in the free-flow regime, the upstream propagation of information through the supply term becomes relevant under congested conditions. The backward wave speed $w_m$ is defined by Eq.~\eqref{eq:ctm_backward_wave_speed} as a function of the link's capacity $Q_c^m$, critical density $\rho_{\text{cr}}^m$, and jam density $\rho_{\text{jam}}^m$.

\begin{equation}
    \label{eq:ctm_backward_wave_speed}
    w_m = \frac{Q_c^m}{\rho_{\text{jam}}^m - \rho_{\text{cr}}^m}
\end{equation}

The critical density $\rho_{\text{cr}}^m$ (per lane) separates the free-flow and congested regimes of a link and can be obtained directly from the triangular fundamental diagram as in Eq.~\eqref{eq:ctm_critical_density}.

\begin{equation}
    \label{eq:ctm_critical_density}
    \rho_{\text{cr}}^m = \frac{Q_c^m}{\lambda_m v_f^m}
\end{equation}

For the last-cell outflow, no direct downstream supply restriction can be formulated in the corresponding flow update equation, since the downstream node may have multiple outgoing links with different densities. Instead, the last-cell outflow in Eq.~\eqref{eq:ctm_flow_update_last_cell} is limited to the maximum inflow $q_{N_m,\max}^m(k+1)$ that the node can accept from this link without violating downstream constraints. The calculation of this value is based on the proportional reduction of node inflows as introduced in Section~\ref{sec:ctm_proportional_flow_reduction}.

\begin{equation}
    \label{eq:ctm_flow_update_last_cell}
    q_{N_m}^m(k+1) = \min \left\{ Q_c^m , \ \lambda_m v_f^m \rho_{N_m}^m (k+1), \ q_{N_m,\max}^m(k+1) \right\}
\end{equation}
\par

\subsubsection{Off-ramp Updates}
\label{sec:ctm_offramp_updates}

Off-ramps represent the remaining type of store-and-forward links, which accept all incoming flow and hold any vehicles exceeding the maximum possible outflow towards the destination in their virtual queue. Formally, the outflow of an off-ramp can be calculated with Eq.~\eqref{eq:ctm_offramp_flow_update} as the minimum of the off-ramp capacity~$Q_c^{\textit{off}}$, the demand for flow, consisting of the upstream inflow~$q_0^{\textit{off}}(k)$ and the current off-ramp queue~$N_{\textit{off}}(k)$, and the downstream supply of space~$q_{N_{\textit{off}},\max}^{\textit{off}}(k+1)$.

\begin{equation}
    \label{eq:ctm_offramp_flow_update}
    q_{\textit{off}}(k+1) = \min \left\{ Q_c^{\textit{off}}, \ q_0^{\textit{off}}(k) + \frac{N_{\textit{off}}(k)}{\Delta t}, \ q_{N_{\textit{off}},\max}^{\textit{off}}(k+1) \right\}
\end{equation}

In case of downstream restrictions, the outflow is limited through the supply term, which is subject to the proportional flow reduction mechanism, described in Section~\ref{sec:ctm_proportional_flow_reduction}. Given the next-step off-ramp flow, the queue length $N_{\textit{off}}(k+1)$ is updated according to Eq.~\eqref{eq:ctm_offramp_queue_update}.

\begin{equation}
    \label{eq:ctm_offramp_queue_update}
    N_{\textit{off}}(k+1) = N_{\textit{off}}(k) + \Delta t \cdot \left[ q_0^{\textit{off}}(k) - q_{\textit{off}}(k+1) \right]
\end{equation}

\subsubsection{Destination Updates}
\label{sec:ctm_destination_updates}

Destinations are the virtual sinks of the macroscopic network without physical properties and therefore impose no restrictions of their own, so that their inflow follows directly from Eq.~\eqref{eq:ctm_destination_flow}. The upper bound set by the flow boundary condition~$q_{\text{bc}}^d(k)$ is instead enforced at the upstream node as part of the maximum node outflow and the proportional reduction of inflows (Section~\ref{sec:ctm_proportional_flow_reduction}).

\begin{equation}
    \label{eq:ctm_destination_flow}
    q_d (k+1) = \beta_n^d (k) \cdot Q_n(k+1) \leq q_{\text{bc}}^d (k)
\end{equation}

\subsubsection{Proportional Node Inflow Reductions}
\label{sec:ctm_proportional_flow_reduction}


Flow conservation is one of the main modelling principles underlying the design of CTM as a numerical discrete-time and discrete-space approximation of the LWR model. Accordingly, every node in the network must satisfy the requirement that the sum of all node inflows from links in~$\mathcal{I}_n$ equals the sum of all node outflows towards links in~$\mathcal{O}_n$, formalised by Eq.~\eqref{eq:ctm_node_conservation_requirement}.

\begin{equation}
    \label{eq:ctm_node_conservation_requirement}
    Q_n(k+1) = \sum_{\mu \in \mathcal{I}_n} q_{N_\mu}^{\mu} (k+1) = \sum_{\nu \in \mathcal{O}_n} q_0^{\nu} (k+1)
\end{equation}

First, the maximum acceptable flows for each outgoing link are determined using Eq.~\eqref{eq:ctm_max_node_outflow_links}, which enables the identification of the bottleneck link and the associated amount of flow. On-ramps do not need to be considered as outgoing links in this context, since they do not impose outflow restrictions under the current network model. Off-ramps, which are modelled as store-and-forward links, only influence the maximum node outflow through their link capacity, while all other excess flow is held in their virtual queue. For virtual destinations, exogenously defined flow boundary conditions $q_0^m (k+1) \leq q_{\text{bc}}^m (k)$ can represent downstream constraints not visible in the cut-out network. For outgoing motorway links, the next-step density of the first cell $\rho_1^m(k+1)$ is calculated with Eq.~\eqref{eq:ctm_density_update} to formulate the supply constraint of this cell.

\begin{equation}
    \label{eq:ctm_max_node_outflow_links}
    q_{0, \max}^m(k+1) = 
    \begin{cases} 
        q_{\text{bc}}^m (k), \quad &m \text{ destination} \\
        Q_c^m, \quad &m \text{ off-ramp} \\
        w_m \cdot \left[ \rho_{\text{jam}}^m - \rho_1^m(k+1) \right] , \quad &m \text{ motorway link}
    \end{cases}
\end{equation}

The maximum amount of flow a node can accept~$Q_n^{\max}(k+1)$ directly results as the smallest ratio between the maximum supported flow of an outgoing link and its turning rate~$\beta_n^m(k)$, as formalised through Eq.~\eqref{eq:ctm_max_node_outflow}, where $\mathcal{O}_n^{\text{on}} \subseteq \mathcal{O}_n$ denotes the set of outgoing on-ramps.

\begin{equation}
    \label{eq:ctm_max_node_outflow}
    Q_n^{\max}(k+1) = 
    \begin{cases}
        \min\limits_{\nu \in \mathcal{O}_n \setminus \mathcal{O}_n^{\text{on}}} \left[ \dfrac{q_{0,\max}^{\nu}(k+1)}{\beta_n^{\nu}(k)} \right], \quad &\mathcal{O}_n \setminus \mathcal{O}_n^{\text{on}} \neq \emptyset \vspace{0.5em} \\
        \infty, \quad &\text{otherwise}
    \end{cases}
\end{equation}

Since the total inflow~$Q_n(k+1)$ into node~$n$ must not exceed the maximum outflow, a violation requires a reduction of all incoming link outflows. Their desired values~${q_{N_m,\text{des}}^m(k+1)}$, i.e.\ the respective flow updates without the supply term, are scaled by the ratio of the maximum outgoing flow~$Q_n^{\max}(k+1)$ and their sum~$Q_n^{\text{des}}(k+1)$, as given by Eq.~\eqref{eq:ctm_proportional_flow_reduction}. This procedure is one established approach to guarantee constraint satisfaction at merge nodes in mesoscopic and macroscopic models~\citep{2003JinProportionalFlowReduction}.

\begin{equation}
    \label{eq:ctm_proportional_flow_reduction}
    q_{N_m, \max}^m (k+1) = 
    \begin{cases}
        q_{N_m, \text{des}}^m (k+1), \quad &Q_n^{\text{des}}(k+1) \leq Q_n^{\max}(k+1) \vspace{0.5em} \\ 
        \dfrac{Q_n^{\max}(k+1)}{Q_n^{\text{des}}(k+1)} \cdot q_{N_m, \text{des}}^m (k+1), \quad &\text{otherwise}
    \end{cases}
\end{equation}

Note that this reduction needs to be applied in Eqs.~\eqref{eq:ctm_onramp_flow} and~\eqref{eq:ctm_offramp_flow_update} for on- and off-ramps and in Eq.~\eqref{eq:ctm_flow_update_last_cell} for motorway links.

%% file: chapters/methodology/metanet.tex
\subsection{METANET Model}
\label{sec:metanet_model}

METANET~\citep{1990PapageorgiouMETANET, 1990MessmerMETANET} is a second-order macroscopic traffic flow model for the simulation of highway stretches. In contrast to CTM, the density update is complemented by a second equation for the vehicle mean speed, while the flows as the third unknown quantity follow from the fundamental relation in Eq.~\eqref{eq:fundamental_relation}. Since all degrees of freedom are thereby fully determined by the model equations, no additional mechanisms such as the proportional flow reduction described in Section~\ref{sec:ctm_proportional_flow_reduction} are required. METANET is applied to the network structure introduced in Section~\ref{sec:network_structure} with formalisations similar to those of previous works~\citep{2002KotsialosMETANETNetwork,2004HegyiMetanet}. \par

\subsubsection{Network Node Mechanics}
\label{sec:metanet_node_mechanics}

While the same notation and equations as for CTM are adopted for the flows through a node (Section~\ref{sec:ctm_flow_nodes}), METANET also relies on the knowledge of the upstream speed~$v_{i-1}^m(k)$ and downstream density~$\rho_{i+1}^m(k)$ values for the update of each cell~$i$ of a motorway link~$m$. These quantities are not directly defined for the first and last cell of a link, respectively, and are therefore replaced with virtual substitutes. \par

The virtual upstream mean speed for the first cell $i=1$ of an outgoing link $m$ at a merge node $n$ with multiple incoming links is computed as the flow-weighted average of the last-cell mean speeds of all incoming motorway links $\mu \in \mathcal{I}_n$ according to Eq.~\eqref{eq:metanet_virtual_upstream_speed}.

\begin{equation}
\label{eq:metanet_virtual_upstream_speed}
    v_0^m(k) = \frac{\sum_{\mu \in \mathcal{I}_n} \left[ v_{N_{\mu}}^{\mu}(k) \cdot q_{N_{\mu}}^{\mu}(k) \right]}{\sum_{\mu \in \mathcal{I}_n} q_{N_{\mu}}^{\mu}(k) }
\end{equation}

If flow on the upstream links collapses fully, the unweighted average of the last-cell mean speeds is used instead. On- and off-ramps are only considered as incoming links in this formulation if no incoming motorway links with modelled dynamics are connected. Since no speed or density values are tracked for store-and-forward links, their free-flow speed~$v_f^{\mu}$ is used as the mean link speed~$v_{N_{\mu}}^{\mu}(k)$. For origins, which are by assumption the only incoming link of their node, the free-flow speed of the considered outgoing link is used as the virtual upstream speed. \pagebreak

The virtual downstream density for the update of the last cell~$i = N_m$ of an incoming link~$m$ at a diverge node~$n$ with multiple outgoing links is computed as the contraharmonic mean of the first-cell densities of all outgoing links~$\nu \in \mathcal{O}_n$, given by Eq.~\eqref{eq:metanet_virtual_downstream_density}.

\begin{equation}
\label{eq:metanet_virtual_downstream_density}
    \rho_{N_m+1}^m(k) = \frac{\sum_{\nu \in \mathcal{O}_n} [\rho_1^{\nu}(k)]^2}{\sum_{\nu \in \mathcal{O}_n} \rho_1^{\nu}(k)}
\end{equation}

For destinations, the exogenous density boundary condition is used as the density value~$\rho_1^{\nu}(k) = \rho_{\text{bc}}^{\nu}(k)$. Outgoing on-ramps and off-ramps are modelled as store-and-forward links and thereby lack a well-defined density. If they are connected to the same node as other outgoing links with defined densities, they are not considered for the computation of the virtual density. Otherwise, free-flow conditions are assumed and the traffic flow through the considered node is not restricted. \par

In the case of a single-input single-output node~$n$ ($|\mathcal{I}_n| = |\mathcal{O}_n| = 1$), the virtual upstream speed and downstream density computations in Eqs.~\eqref{eq:metanet_virtual_upstream_speed} and~\eqref{eq:metanet_virtual_downstream_density} simplify to the last-cell mean speed and the first-cell density of the incoming and outgoing links, respectively. \par

\subsubsection{Motorway Link Updates}
\label{sec:metanet_motorway_link_updates}

As for CTM, each motorway link~$m$ is subdivided into $N_m$~cells with associated flow~$q_i^m(k)$, per-lane density~$\rho_i^m(k)$, and mean speed~$v_i^m(k)$. The calculation of the next-step density for each cell remains unchanged and is given by Eq.~\eqref{eq:ctm_density_update}. The mean speeds, however, follow from the second-order update in Eq.~\eqref{eq:metanet_speed_update}.

\begin{equation}
\label{eq:metanet_speed_update}
\begin{split}
v_i^m(k+1) = \ & v_i^m(k) + \frac{\Delta t}{\tau} \big[ V_S^m[\rho_i^m(k)] - v_i^m(k) \big] \\
& + \frac{\Delta t}{L_i^m} v_i^m(k) \ \big[ v_{i-1}^m(k) - v_i^m(k) \big] \\
& - \frac{\nu \Delta t}{\tau L_i^m} \frac{\rho_{i+1}^m(k) - \rho_i^m(k)}{\rho_i^m(k) + \kappa} \\
& - \frac{\delta \Delta t}{\lambda_m L_1^m} \frac{q_{\text{on}}(k) v_1^m(k)}{\rho_1^m(k) + \kappa} \\
& - \frac{\phi \Delta t}{L_{N_m}^m \lambda_m} \frac{\Delta \lambda_m \rho_{N_m}^m(k) \ [v_{N_m}^m(k)]^2}{\rho_{\text{cr}}^m}
\end{split}
\end{equation}

\noindent $V_S^m$ denotes the link \textit{stationary} or \textit{equilibrium speed} for a given density, defined through the exponential fundamental diagram shape for METANET and formalised in Eq.~\eqref{eq:stationary_speed_metanet}.

\begin{equation}
\label{eq:stationary_speed_metanet}
    V_S^m[\rho_i^m(k)] = v_f^m \exp \left[ - \frac{1}{\alpha_m} \left( \frac{\rho_i^m(k)}{\rho_{\text{cr}}^m} \right)^{\alpha_m} \right]
\end{equation}

The speed update equation consists of a relaxation term, describing the drivers' desire to converge to the stationary speed~$V_S^m[\rho_i^m(k)]$, a convection term, modelling the impact of speed changes across cells, and an anticipation term, representing anticipatory behaviour by drivers due to observed downstream changes in traffic conditions. In case the upstream node of the considered motorway link is connected to an on-ramp~$on$, a speed reduction in the first cell proportional to the on-ramp flow~$q_{\text{on}}(k)$ represents merging effects. Similarly, if the link is connected to a single-input single-output downstream node combined with a lane drop (downstream link indexed as $m+1$), an additional anticipation term for lane drops $\Delta \lambda_m = \lambda_m - \lambda_{m+1}$ can be included for the update of the last cell. For all other cells, $q_{\text{on}}(k) = 0$ and $\Delta \lambda_m = 0$ are assumed. \par

In general, the free-flow speed~$v_f^m$, the jam density~$\rho_{\text{jam}}^m$, and the parameters $\alpha_m$, $\tau$, $\nu$, $\kappa$, $\delta$, and $\phi$ are constant, potentially link-dependent, model parameters that need to be determined through calibration. Since capacity flow is associated with the system operating at its critical density, the corresponding numerical value follows from equating the equilibrium flow at this point with the capacity, as in Eq.~\eqref{eq:metanet_critical_density}.

\begin{equation}
\label{eq:metanet_critical_density}
    Q_c^m \overset{!}{=} \lambda_m \rho_{\text{cr}}^m V_S^m [\rho_{\text{cr}}^m] \quad \Rightarrow \quad \rho_{\text{cr}}^m = \frac{Q_c^m}{\lambda_m v_f^m \cdot \exp \left( -\frac{1}{\alpha_m} \right)}
\end{equation}

Given the next-step density and speed values through the METANET model update equations, a transformation of the fundamental relation directly results in Eq.~\eqref{eq:metanet_next_step_flow} for the computation of the next-step cell flow~$q_i^m(k+1)$.

\begin{equation}
\label{eq:metanet_next_step_flow}
    q_i^m(k+1) = \lambda_m \cdot \rho_i^m(k+1) \cdot v_i^m(k+1)
\end{equation}

Note that while the application of the fundamental relation ensures consistent values for the traffic density, speed, and flow within a cell, the overall flow is no longer explicitly bounded by the link capacity, as is the case for CTM through the capacity term in Eq.~\eqref{eq:ctm_flow_update}. Accordingly, it is possible that flows computed by METANET temporarily exceed the specified link capacity, mimicking realistic transient effects during the formation and propagation of congestion and other dynamic effects throughout a network. \par

\subsubsection{Origin and On-ramp Updates}
\label{sec:metanet_origin_onramp_update}

As before, origins and on-ramps are modelled as store-and-forward links, characterised by a flow value and a virtual queue length. If the connected downstream node only has a single outgoing motorway link, the limited downstream supply of space is also taken into account. Otherwise, the downstream backward wave speed~$w_{m+1}$ is not well defined and the supply of space is set to infinity. The total demand for the link once more consists of the upstream demand~$d_m(k)$, given by the exogenous demand for origins and the link inflow~$q_0^m(k)$ for on-ramps, and the current queue length~$N_m(k)$. The next-step link flows and queue lengths can then be calculated in terms of the link capacity~$Q_c^m$ (infinite for origins), the demand for flow, and the downstream supply of space, according to Eqs.~\eqref{eq:metanet_origin_onramp_flow_update} and \eqref{eq:metanet_origin_onramp_queue_update}. For simplicity, it is assumed that the single downstream link, if it exists, is indexed with $m+1$, with its backward wave speed~$w_{m+1}$ defined as in Eq.~\eqref{eq:ctm_backward_wave_speed}, using the critical density from Eq.~\eqref{eq:metanet_critical_density}.

\begin{align}
    \label{eq:metanet_origin_onramp_flow_update}
    q_m(k+1) &= \min \left\{ Q_c^m, \ d_m(k) + \frac{N_m(k)}{\Delta t}, \ w_{m+1} \cdot (\rho_{\text{jam}}^{m+1} - \rho_1^{m+1}(k)) \right\} \\
    \label{eq:metanet_origin_onramp_queue_update}
    N_m(k+1) &= N_m(k) + \Delta t \cdot \big[ d_m(k) - q_m(k+1) \big]
\end{align}

As for CTM, origins connected to on-ramps are not subject to any capacity or downstream supply restrictions, thereby acting as simple forwarding elements of the demand. Origins connected directly to a motorway link, however, may still hold vehicles in their virtual queues under congested conditions on the highway. \par

\subsubsection{Off-ramp Updates}
\label{sec:metanet_offramp_updates}

Off-ramps continue to be modelled as store-and-forward links, but, unlike in CTM, accept all incoming flow~$q_0^{\textit{off}}(k)$ from the connected upstream node without imposing capacity restrictions on upstream components. Conversely, their outflow towards the linked destination~$d$ is limited by the off-ramp's capacity~$Q_c^{\textit{off}}$, the total demand consisting of the inflow and the current queue, and the downstream density boundary condition~$\rho_{\text{bc}}^d(k)$, according to Eq.~\eqref{eq:metanet_offramp_flow_update}. The backward wave speed~$w_{\textit{off}}$ is defined analogously to~$w_{m+1}$ in Section~\ref{sec:metanet_origin_onramp_update}, using the off-ramp's own attributes.

\begin{equation}
\label{eq:metanet_offramp_flow_update}
    q_{\textit{off}}(k+1) = \min \left\{ Q_c^{\textit{off}}, \ q_0^{\textit{off}}(k) + \frac{N_{\textit{off}}(k)}{\Delta t}, \ w_{\textit{off}} \cdot \left[ \rho_{\text{jam}}^{\textit{off}} - \rho_{\text{bc}}^d (k) \right] \right\}
\end{equation}

Given the next-step off-ramp flow $q_{\textit{off}}(k+1)$, the virtual queue length of the store-and-forward link can again be updated using Eq.~\eqref{eq:ctm_offramp_queue_update}.

\subsubsection{Destination Updates}
\label{sec:metanet_destination_updates}

As for CTM, destinations act as virtual sinks without capacity restrictions and consume all flow forwarded to them by the connected upstream node, as given by Eq.~\eqref{eq:metanet_destination_outflow}. Specified density boundary conditions~$\rho_{\text{bc}}^d(k)$ are taken into account when updating the upstream links, thereby implicitly limiting the flow towards the destination.

\begin{equation}
\label{eq:metanet_destination_outflow}
    q_d(k+1) = \beta_n^d(k) \cdot Q_n(k+1)
\end{equation}

%% file: chapters/methodology/controllers.tex
\subsection{Controllers}
\label{sec:controllers}

Congestion in highway networks not only increases the average travel time of all involved drivers, but also results in a reduction of the achievable throughput and an associated underutilisation of the available infrastructure. Variable speed limits (VSL) and ramp metering are among the most established control approaches to counteract this. Both can generally be applied in computationally efficient macroscopic traffic simulations, enabling large-scale studies of their respective impact. Ramp metering, specifically, limits the inflow of vehicles entering the highway network through an on-ramp~$m$ to a metering rate~$r_m(k)$ based on measured mainline traffic states. In both models, this rate enters the on-ramp flow update as an additional upper bound according to Eq.~\eqref{eq:onramp_metered_ramp_inflow}, where the downstream supply of space~$q_{N_m,\max}^m(k+1)$ results from the proportional reduction in Eq.~\eqref{eq:ctm_proportional_flow_reduction} for CTM (then acting on the already metered flow) and from the backward wave term in Eq.~\eqref{eq:metanet_origin_onramp_flow_update} for METANET. Vehicles held back by the metering rate stay in the virtual queue, whose update in Eqs.~\eqref{eq:ctm_onramp_queue_update} and~\eqref{eq:metanet_origin_onramp_queue_update} remains unchanged. For unmetered on-ramps, setting $r_m(k) = \infty$ recovers the original flow updates.

\begin{equation}
\label{eq:onramp_metered_ramp_inflow}
    q_m(k+1) = \min \left\{ Q_c^m, \ \max \{ r_m(k), \ 0 \}, \ q_0^m(k) + \frac{N_m(k)}{\Delta t}, \ q_{N_m,\max}^m(k+1) \right\}
\end{equation}

Numerous formulations have been proposed in the literature for the computation of the ramp metering rate~$r_m(k)$, ranging from optimisation-based approaches to rule-based solutions~\citep{2019ZhaoReviewRampMetering}. While most of these methods are compatible with macroscopic traffic flow models, the current work focuses on the latter. Depending on whether~$r_m(k)$ is determined independently for each on-ramp or jointly for a group of on-ramps based on measurements from multiple locations, local approaches such as ALINEA~\citep{1991PapageorgiouALINEA} or demand-capacity (DC)~\citep{1975MasherDC} are distinguished from coordinated ones such as METALINE~\citep{1990PapageorgiouMETALINE} or heuristic ramp metering coordination (HERO)~\citep{2010PapamichailHERO}. As representatives of the respective groups, reference implementations are provided for ALINEA and METALINE. \par

Representing local ramp metering algorithms, an ALINEA controller updates the metering rate~$r_m(k)$ of an on-ramp~$m$ over time as an I-type feedback regulator. Its tracking objective is a given density set point~$\rho_{\text{set}}^{\mu}$, typically chosen as the critical density~$\rho_{\text{cr}}^{\mu}$ for maximum throughput, specified for the measurement location in cell~$j$ on link~$\mu$. Together with the gain parameter~$K_I > 0$, Eq.~\eqref{eq:alinea_ramp_metering} describes the calculation of the metering rate. The incremental form, which adds the correction term to the previous on-ramp flow~$q_m(k)$, realises the integral action without an explicit summation of past control errors or an additional accumulation variable as part of the state. Since the measured value of this flow is used instead of the previous metering rate, integrator wind-up is also avoided automatically in cases where the rate is not reached, for example due to limited on-ramp demand. \par

Typically, cells downstream of the on-ramp and upstream of a potential bottleneck are chosen as measurement locations. As both the cell size~$L_j^{\mu}$ and the simulation time step~$\Delta t$ are constant quantities, the control law may also be written in a compact form with a transformed gain~$K_I' = K_I L_j^{\mu} / \Delta t$. Note that this density-based definition corresponds to the original occupancy-based formulation~\citep{1991PapageorgiouALINEA} up to a constant scaling of the gain, assuming a constant effective vehicle length.

\begin{equation}
\label{eq:alinea_ramp_metering}
    r_m(k) = q_m(k) + \frac{K_I L_j^{\mu}}{\Delta t} [\rho_{\text{set}}^{\mu} - \rho_j^{\mu}(k)] = q_m(k) + K_I' [\rho_{\text{set}}^{\mu} - \rho_j^{\mu}(k)]
\end{equation}

Controlling each on-ramp individually based on a single reference location, local strategies cannot account for the interactions between neighbouring on-ramps, which coordinated ramp metering approaches explicitly exploit. Representing this class, a reduced version of METALINE~\citep{1990PapageorgiouMETALINE} with integral feedback only, based on measurements from several locations, is considered, distributing the control effort across multiple on-ramps and reducing myopia. Each element of the selected measurements~$\boldsymbol{\rho}(k)$ is assigned a corresponding set point in~$\boldsymbol{\rho}_{\text{set}}$, while a gain matrix~$\boldsymbol{K}_{\text{METALINE}}$ weights the impact of the respective error terms on the ramp metering rate. Each row~$\boldsymbol{K}_{\text{METALINE}}^m$ of the gain matrix determines the correction term for one of the coordinated on-ramps~$m$ according to Eq.~\eqref{eq:metaline_ramp_metering}. Note that a purely diagonal gain matrix coincides with uncoordinated local ramp metering using the ALINEA rule.

\begin{equation}
\label{eq:metaline_ramp_metering}
    r_m(k) = q_m(k) + \boldsymbol{K}_{\text{METALINE}}^m \cdot [\boldsymbol{\rho}_{\text{set}} - \boldsymbol{\rho}(k)]
\end{equation}

Independent of the selected strategy, the metering rate~$r_m(k)$ may be updated at a lower frequency~$1/T_c$ than the simulation frequency, with $T_c$ an integer multiple of~$\Delta t$ ($T_c = \Delta t$ by default), to reflect realistic update intervals of ramp metering signals. In between control updates, the metering rate is held constant. Additionally, if a maximum queue length~$N_m^{\max}$ is specified for an on-ramp~$m$, the rates computed by ALINEA and METALINE are lower-bounded by a queue control term according to Eq.~\eqref{eq:queue_control}. This term corresponds to the rate which reduces the current queue length~$N_m(k)$ to its maximum value by the next control update, assuming a constant inflow~$q_0^m(k)$. The modified metering rate~$\bar{r}_m(k)$ then replaces~$r_m(k)$ in Eq.~\eqref{eq:onramp_metered_ramp_inflow}. \par

\begin{equation}
\label{eq:queue_control}
    \bar{r}_m(k) = \max \left\{ r_m(k), \ \frac{N_m(k) - N_m^{\max}}{T_c} + q_0^m(k) \right\}
\end{equation}

Beyond the provided implementations for ALINEA, METALINE, and a fixed-rate metering controller, the library supports a wide range of custom rule-based ramp metering strategies through a general interface. \par

%% file: chapters/methodology/calibration.tex
\subsection{Calibration}
\label{sec:macroscopic_model_calibration}


In order to use macroscopic traffic flow models effectively for the simulation of traffic in a specific network, their parameters need to be calibrated based on data, typically obtained from stationary detectors. For case studies of planned infrastructure, results produced by a well-calibrated microsimulation can be used in place of sensor measurements. \par

Fitting a set of unknown parameters based on potentially noisy observations is a well-studied problem for which many methods, such as least-squares regression, particle swarm optimisation (PSO), or the genetic algorithm (GA), have already been applied to traffic models~\citep{2022WangMETANETCalibration}. Since the focus of this work is to briefly demonstrate the calibration of CTM and METANET for general networks in the context of this library rather than to identify the best-suited approach, a sliding-window non-linear least-squares regression with configurable window size~$w$ and stride~$s$ is implemented. With on- and off-ramps being represented as simplified store-and-forward links, only the recorded flows, densities, and speeds in the motorway cells are considered. \par

To avoid biasing the calibration towards states with higher absolute values, the residuals are normalised by the mean flow~$\overline{q}_m$, mean density~$\overline{\rho}_m$, and mean speed~$\overline{v}_m$ of the corresponding link~$m$, computed from the individual cell measurements~$\tilde{q}_i^m(k)$ over all samples~$k \in \{0, \dots, K\}$ according to Eq.~\eqref{eq:mean_link_flow_computation} (analogous for density and speed).

\begin{equation}
\label{eq:mean_link_flow_computation}
    \overline{q}_m = \frac{1}{K+1} \sum_{k = 0}^{K} \left[ \frac{1}{N_m} \sum_{i = 1}^{N_m} \tilde{q}_i^m(k) \right]
\end{equation}

Moreover, to better capture the dynamics of the system, the predicted states~$\hat{\boldsymbol{x}}(k|k_w)$ within a window starting at sample~$k_w$ are computed recursively based on a smoothed initial state~$\tilde{\boldsymbol{x}}^{\text{avg}}(k_w)$, the parameter estimate~$\hat{\boldsymbol{\theta}}$, the inputs~$\boldsymbol{u}(k)$ generated by any embedded controllers, and the known disturbance signals~$\boldsymbol{d}(k)$ according to Eqs.~\eqref{eq:multi_step_prediction}.

\begin{subequations}
\label{eq:multi_step_prediction}
\begin{align}
    \hat{\boldsymbol{x}}(k_w|k_w) &= \tilde{\boldsymbol{x}}^{\text{avg}}(k_w) \\
    \hat{\boldsymbol{x}}(k_w + 1 | k_w) &= \boldsymbol{f}\big( \hat{\boldsymbol{x}}(k_w|k_w), \boldsymbol{u}(k_w), \boldsymbol{d}(k_w), \hat{\boldsymbol{\theta}} \big) \\
    \nonumber \hat{\boldsymbol{x}}(k_w + 2 | k_w) &= \boldsymbol{f}\big( \hat{\boldsymbol{x}}(k_w + 1|k_w), \boldsymbol{u}(k_w + 1), \boldsymbol{d}(k_w + 1), \hat{\boldsymbol{\theta}} \big) \\ 
    &= \boldsymbol{f}\big( \boldsymbol{f}\big( \hat{\boldsymbol{x}}(k_w|k_w), \boldsymbol{u}(k_w), \boldsymbol{d}(k_w), \hat{\boldsymbol{\theta}} \big), \boldsymbol{u}(k_w + 1), \boldsymbol{d}(k_w + 1), \hat{\boldsymbol{\theta}} \big)
\end{align}
\end{subequations}

Since noise in the initial state propagates through the entire prediction and biases the calibrated parameters, each window starts from a centred moving average~$\tilde{\boldsymbol{x}}^{\text{avg}}(k_w)$ over an odd number~$n_a$ of samples ($n_a = 5$ by default) according to Eq.~\eqref{eq:window_initial_state_smoothing}. The residuals, which quantify the remaining prediction error, continue to be computed with respect to the unsmoothed data. \par

\begin{equation}
\label{eq:window_initial_state_smoothing}
    \tilde{\boldsymbol{x}}^{\text{avg}}(k_w) = \frac{1}{n_a} \sum_{l = -(n_a - 1)/2}^{(n_a - 1)/2} \tilde{\boldsymbol{x}}(k_w + l)
\end{equation}

The predicted flow, density, and speed values for cell~$i$ on link~$m$, extracted from the state vector~$\hat{\boldsymbol{x}}(k|k_w)$, are denoted by $\hat{q}_i^m(k|k_w)$, $\hat{\rho}_i^m(k|k_w)$, and $\hat{v}_i^m(k|k_w)$, respectively. For numerical stability, the mean values are lower-bounded to $1.0$ in their respective units. The residuals are then computed according to Eqs.~\eqref{eq:residual_computation_calibration}. 

\begin{subequations}
\label{eq:residual_computation_calibration}
\begin{equation}
    r_i^{m,q}(k | k_w) = \frac{\tilde{q}_i^m (k) - \hat{q}_i^m(k | k_w)}{\max\{ 1.0, \ \overline{q}_m \}}
\end{equation}
\begin{equation}
    r_i^{m,\rho} (k | k_w) = \frac{\tilde{\rho}_i^m (k) - \hat{\rho}_i^m (k | k_w)}{\max\{ 1.0, \ \overline{\rho}_m \}}
\end{equation}
\begin{equation}
    r_i^{m,v} (k | k_w) = \frac{\tilde{v}_i^m (k) - \hat{v}_i^m (k | k_w)}{\max\{ 1.0, \ \overline{v}_m \}}
\end{equation}
\end{subequations}

Denoting the set of all motorway links in the considered scenario as~$\mathcal{M}$, the number of windows as~$n_w = \lceil (K + 1 - w)/s \rceil + 1$, and the number of prediction steps in window~$\omega$, starting at sample~$k_w = \omega s$, as~$w_\omega = \min\{w, K - \omega s\}$, the calibration problem is formalised by Eq.~\eqref{eq:regression_loss_calibration}.

\begin{equation}
\label{eq:regression_loss_calibration}
    \hat{\boldsymbol{\theta}} = \operatorname*{arg\,min}_{\boldsymbol{\theta}_{\min} \leq \boldsymbol{\theta} \leq \boldsymbol{\theta}_{\max}} \sum_{\mu \in \mathcal{M}} \sum_{\omega = 0}^{n_w - 1} \sum_{j = 1}^{w_\omega} \sum_{i = 1}^{N_{\mu}} \sum_{z \in \{q, \rho, v\}} \big[ r_i^{\mu,z}(\omega s + j \,|\, \omega s) \big]^2 + \lambda \sum_{\theta_p \in \Theta} \left[ \ln \bigg( \frac{\theta_p}{\theta_p^{\text{ref}}} \bigg) \right]^2
\end{equation}

In Eq.~\eqref{eq:regression_loss_calibration}, the quadratic loss is augmented by an optional relative Tikhonov regularisation with weight~$\lambda \geq 0$, which penalises the logarithmic deviation of each calibrated parameter~$\theta_p \in \Theta$ from a reference value~$\theta_p^{\text{ref}}$. This formulation renders the penalty independent of the magnitudes and units of the individual parameters. While~$\Theta$ may generally contain any combination of model parameters, including fundamental-diagram-related infrastructure parameters, it is limited to~$\tau$, $\nu$, $\kappa$, $\delta$, $\phi$, and either a global exponent~$\alpha$ or link-specific exponents~$\alpha_m$ for METANET in this work, with the free-flow speeds, jam densities, and lane capacities being taken directly from the link attributes. By default, the parameter values listed in~\citet{2002KotsialosIntegratedControl} serve as initialisation values and regularisation references. Except for~$\phi$, the bounds~$\boldsymbol{\theta}_{\min}$ and~$\boldsymbol{\theta}_{\max}$ largely follow the calibration ranges used in~\citet{2025ZhaoBoundedMETANET}, with the lower bound of~$\tau$ raised to the simulation time step for stability. The resulting bounded least-squares regression is solved with a trust-region reflective algorithm. To reduce the risk of converging to a local minimum, the optimisation can optionally be restarted from different initial guesses obtained through Latin hypercube sampling. \par

Finally, the window size~$w$ also represents an important trade-off parameter for the calibration, since larger windows expose the optimiser to more informative system trajectories, while potentially also being subject to an increased accumulation of drift due to noise, model mismatches, or suboptimal parameters. If a strong correlation between specific model parameters is observed despite otherwise informative data and assumed parameter observability, a stronger regularisation can be applied or the bounds of one of the affected parameters can be tightened. \par

%% file: chapters/results.tex
\section{Results}
\label{sec:results}

\input{chapters/results/setup}

\input{chapters/results/model_comparison}

\input{chapters/results/ramp_metering}

\input{chapters/results/calibration}

%% file: chapters/results/setup.tex
\subsection{Setup}
\label{sec:results_setup}

\begin{figure}[htb]
    \centering
    \includegraphics[page=1,width=\textwidth]{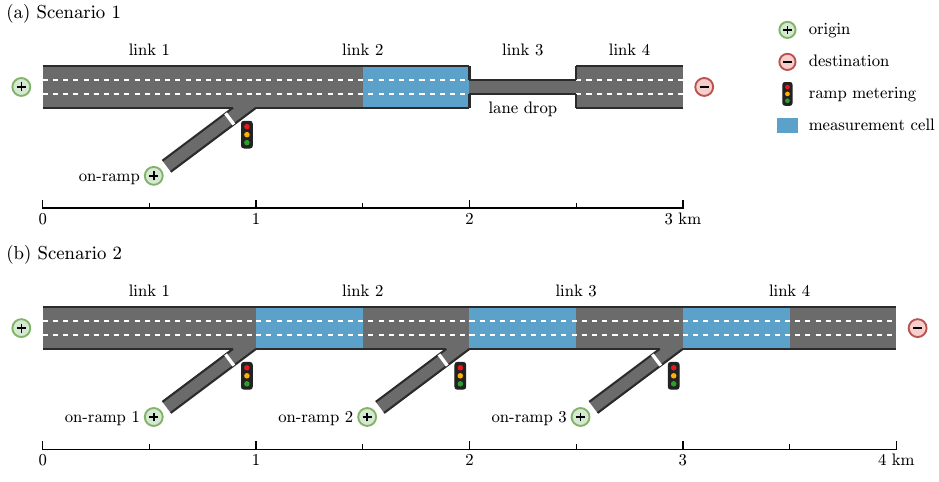}\\
    \caption{Evaluation scenarios for the demonstration of the library's core functionalities. Individual cells of~$500~\si{m}$ along the links are indicated by small ticks on the scale bars, while traffic signals mark optional ramp metering infrastructure, and the available measurement cells for the provided ALINEA and METALINE controllers are highlighted in blue.}
    \label{fig:results_scenarios}
\end{figure}

This section demonstrates the functionalities of the developed library for macroscopic traffic simulation based on two highway stretches visualised in Fig.~\ref{fig:results_scenarios}. Scenario~1 combines an on-ramp with a bottleneck segment, serving as the basis of a comparison of CTM and METANET in Section~\ref{sec:results_model_comparison} and an example application of the calibration process in Section~\ref{sec:results_calibration}. Scenario~2 removes the lane drop, extends the homogeneous part of the highway, and includes three on-ramps to showcase the possibility to investigate both local and coordinated ramp metering approaches in Section~\ref{sec:results_ramp_metering}. All results (figures and tables) presented in this section can be fully reproduced with the scripts in the \texttt{paper} directory of the code repository. \par

All motorway links and on-ramps are defined with a lane capacity of $2000~\si{veh/h/lane}$, a free-flow speed of $v_f^m = 100~\si{km/h}$, and a jam density of $\rho_{\text{jam}}^m = 180~\si{veh/km/lane}$, resulting in link capacities of $Q_c^m = 6000~\si{veh/h}$ and $Q_c^m = 2000~\si{veh/h}$ for the standard mainline segments and the bottleneck and on-ramp segments, respectively. In accordance with the CFL condition in Eq.~\eqref{eq:cfl_condition} and a simulation time step of $\Delta t = 10~\si{s}$, a cell size of $L_{\text{des}} = 500~\si{m}$ is chosen. During simulation, each network is initialised as empty and the boundary conditions at the virtual destinations are selected such that they do not restrict the outflow. Unless stated otherwise, METANET uses the parameters $\tau = 22~\si{s}$, $\nu = 15~\si{km^2/h}$, $\kappa = 10~\si{veh/km/lane}$, $\delta = 1.4$, $\phi = 10$, and a single $\alpha = 2$ applied to all links. All values lie within the calibration bounds from Section~\ref{sec:macroscopic_model_calibration} and serve as the ground truth in the corresponding example. Using Eqs.~\eqref{eq:ctm_critical_density} and~\eqref{eq:metanet_critical_density}, the critical density results as $\rho_{\text{cr}}^{\text{CTM}} = 20~\si{veh/km/lane}$ for CTM and $\rho_{\text{cr}}^{\text{METANET}} = 33~\si{veh/km/lane}$ for METANET. \par

The vehicles entering the network through each origin~$o$ follow a trapezoidal demand profile given by Eq.~\eqref{eq:trapezoidal_demand} in both scenarios. Demands rise linearly until they reach their peak value~$d_o^{\max}$ at time~$t_{\text{a}}$, thereafter stay constant up to~$t_{\text{b}}$, before finally decreasing linearly to zero at $t_{\text{end}} = 60~\si{min}$.

\begin{equation}
\label{eq:trapezoidal_demand}
    d_o(k) = d_o^{\max} \cdot \max \left\{ 0, \ \min \left\{ \frac{t_k}{t_{\text{a}}}, \ 1, \ \frac{t_{\text{end}} - t_k}{t_{\text{end}} - t_{\text{b}}} \right\} \right\}, \quad t_k = k \Delta t
\end{equation}

For Scenario~1, the mainline and on-ramp demands are parametrised by $(d_o^{\max}, t_{\text{a}}, t_{\text{b}}) = (1500~\si{veh/h}, 7.5~\si{min}, 52.5~\si{min})$ and $(1500~\si{veh/h}, 15~\si{min}, 45~\si{min})$, respectively, resulting in a maximum total demand of $3000~\si{veh/h}$ at the bottleneck, clearly exceeding its capacity after the lane drop. In Scenario~2, a profile with $(3500~\si{veh/h}, 5~\si{min}, 30~\si{min})$ defines the mainline demand, while each on-ramp demand follows $(1500~\si{veh/h}, 15~\si{min}, 45~\si{min})$. Although all inflows remain below their capacity limits, the total demand of up to $8000~\si{veh/h}$ downstream of the last on-ramp exceeds the mainline capacity. The simulation horizons are chosen as $100~\si{min}$ for Scenario~1 and $95~\si{min}$ for Scenario~2 to ensure that all vehicles have left the network at the end of each run, facilitating the comparability of core metrics across variants. \par

In the controlled variants of the scenarios, ALINEA or METALINE is applied to the on-ramps marked with traffic signals in Fig.~\ref{fig:results_scenarios}, with the densities being measured at the cells highlighted in blue. While ALINEA, as a local ramp metering method, always considers the first measurement cell downstream of the controlled on-ramp, METALINE combines all three available measurements in Scenario~2. Specific settings and the effectiveness of the respective controllers in the simulation framework are discussed in Section~\ref{sec:results_ramp_metering}. \par

In addition to the quantities already tracked as states of the simulation, the different variants are evaluated in terms of the total time spent~(TTS) by all vehicles in the network. It is calculated over $K$~steps according to Eq.~\eqref{eq:total_time_spent}, with $\mathcal{M}$ denoting the set of all motorway links and $\mathcal{S}$ the set of all store-and-forward links. The first term in brackets equals the vehicle hours travelled~(VHT) on motorway links and the second one the time spent in virtual queues. \par

\begin{equation}
\label{eq:total_time_spent}
    \text{TTS} = \Delta t \sum_{k = 0}^{K - 1} \left[ \sum_{\mu \in \mathcal{M}} \sum_{i = 1}^{N_{\mu}} \lambda_{\mu} L_i^{\mu} \rho_i^{\mu}(k) + \sum_{m \in \mathcal{S}} N_m(k) \right]
\end{equation}

%% file: chapters/results/model_comparison.tex
\subsection{Model Comparison}
\label{sec:results_model_comparison}

\begin{figure}[tb]
    \centering
    \includegraphics[page=1,width=\textwidth]{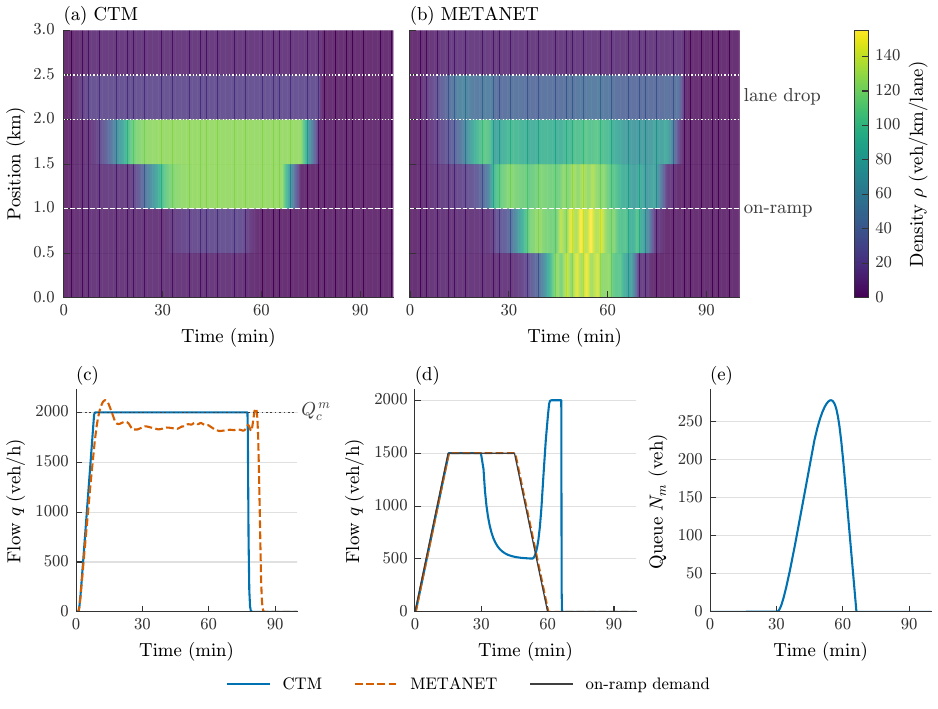}\\
    \caption{Simulation results for Scenario~1 using CTM and METANET without ramp metering. (a), (b) Evolution of densities through space and time, with the dashed lines marking the on-ramp merge and the dotted lines delimiting the bottleneck segment. (c) Outflow of the bottleneck segment and its capacity~$Q_c^m$. (d) On-ramp demand and flow. (e) On-ramp queue length~$N_m$.}
    \label{fig:results_model_comparison}
\end{figure}

Fig.~\ref{fig:results_model_comparison} reports the simulation results for Scenario~1 obtained with CTM and METANET. While the excess demand results in a traffic jam upstream of the lane drop for both models, recognisable by the high densities in Fig.~\ref{fig:results_model_comparison}(a) and~(b), the congestion propagation patterns and discharge rates at the bottleneck differ substantially. \par

Using CTM, the inflow and outflow of the bottleneck segment are limited by its supply and capacity terms in Eqs.~\eqref{eq:ctm_max_node_outflow_links} and~\eqref{eq:ctm_flow_update_last_cell}, respectively, meaning that vehicles are accepted and discharged at a rate of exactly $Q_c^m = 2000~\si{veh/h}$ during peak demand as shown in Fig.~\ref{fig:results_model_comparison}(c). Additional traffic results in the formation of congestion directly ahead of the lane drop. Propagating further upstream, the dense traffic eventually reaches the on-ramp, where the proportional flow reduction mechanism introduced in Eq.~\eqref{eq:ctm_proportional_flow_reduction} distributes the remaining supply according to the desired inflows, bounded by the respective link capacities. With the chosen allocation mechanism, the on-ramp flow is reduced to about $500~\si{veh/h}$ and the excess vehicles are held in its virtual queue, visualised in Fig.~\ref{fig:results_model_comparison}(d) and~(e), while the link upstream of the merge remains largely free of congestion. Once the inflow from the mainline origin decreases, the on-ramp releases vehicles at capacity. \par

In contrast, the supply term of the METANET on-ramp update in Eq.~\eqref{eq:metanet_origin_onramp_flow_update} never restricts the inflow of vehicles in this scenario. Congestion therefore only manifests along the mainline, affecting all motorway links upstream of the lane drop. At the bottleneck itself, the flow briefly exceeds the capacity due to transient effects discussed in Section~\ref{sec:metanet_motorway_link_updates}, while staying around $1850~\si{veh/h}$ for the rest of the peak-demand period. \par

%% file: chapters/results/ramp_metering.tex
\subsection{Ramp Metering}
\label{sec:results_ramp_metering}

\begin{figure}[htb]
    \centering
    \includegraphics[page=1,width=\textwidth]{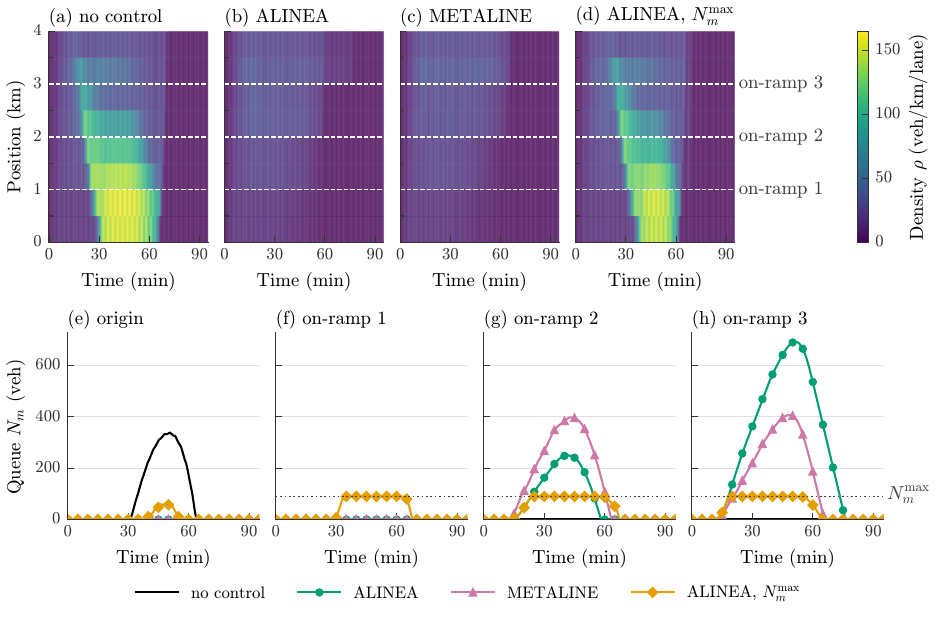}\\
    \caption{Simulation results for Scenario~2 using METANET with and without ramp metering. (a)-(d) Evolution of densities through space and time, with the dashed lines marking the on-ramp merges. (e)-(h) Queue lengths~$N_m$ at the mainline origin and on-ramps, with the dotted lines indicating the maximum queue length~$N_m^{\max}$.}    
    \label{fig:results_ramp_metering}
\end{figure}

The simulations in Section~\ref{sec:results_model_comparison} demonstrate that under CTM dynamics bottlenecks discharge vehicles at their capacity, meaning that ramp metering cannot increase the overall throughput, but only shift waiting times between the mainline and on-ramps in the considered scenarios, where on-ramp capacity is not the limiting factor. This section therefore focuses on analysing the results from Scenario~2 using METANET, reported in Fig.~\ref{fig:results_ramp_metering} and Table~\ref{tab:results_ramp_metering}. For local ramp metering, ALINEA is applied to each on-ramp individually with a gain of $K_I' = 5$ and a density set point of $\rho_{\text{set}}^{\mu} = 30~\si{veh/km/lane}$, placed slightly below the critical density $\rho_{\text{cr}}^{\text{METANET}}$ to avoid overshoots. Representing the coordinated controllers, METALINE jointly meters all three on-ramps with identical set points and manually tuned gains, given by the matrix in Eq.~\eqref{eq:results_metaline_gain_matrix}, including significant feedback components from measurements further downstream. \par

\begin{equation}
\label{eq:results_metaline_gain_matrix}
    \boldsymbol{K}_{\text{METALINE}} = \begin{bmatrix} 5 & 10 & 10 \\ 1 & 5 & 10 \\ 1 & 1 & 5 \end{bmatrix}
\end{equation}

\begin{table}[htb]
    \centering
    \input{tables/results_ramp_metering.tex}
    \caption{Performance of the ramp metering variants applied to METANET simulations of Scenario~2, evaluated in terms of TTS and its relative change compared to the uncontrolled baseline, VHT on motorway links, time spent in virtual queues, mean speed~$\bar{v}$ as the ratio of vehicle kilometres travelled~(VKT) to VHT, maximum density, and maximum queue lengths~$N_m$ over all on-ramps and at the mainline origin.}
    \label{tab:results_ramp_metering}
\end{table}

In the uncontrolled case, congestion first forms downstream of on-ramp~3, where the accumulated demand exceeds the highway capacity, and propagates upstream, eventually reaching the mainline origin, visible in Fig.~\ref{fig:results_ramp_metering}(a) and~(e). While a virtual queue builds up at the origin, on-ramp inflows are hardly affected under METANET dynamics without ramp metering. Both ALINEA and METALINE address this traffic breakdown by keeping the mainline densities closer to the critical density for maximum throughput, recognisable by the uniformly lower values in Fig.~\ref{fig:results_ramp_metering}(b) and~(c). Table~\ref{tab:results_ramp_metering} supports this observation, with the maximum mainline density dropping from $165.1$ to below $40~\si{veh/km/lane}$ and the mean speed~$\bar{v}$ increasing from $20.8$ to about $75~\si{km/h}$. While storing vehicles temporarily on the on-ramps increases the time spent in virtual queues from $120.9$ to over $400~\si{veh.h}$, the achieved reduction in VHT on the mainline from $799.9$ to about $222~\si{veh.h}$ outweighs this increase, lowering the overall TTS by $19.4~\%$ for ALINEA and $31.6~\%$ for METALINE. \par

Both controllers, without a maximum queue length being specified, leave on-ramp~1 practically unmetered as shown in Fig.~\ref{fig:results_ramp_metering}(f). Since ALINEA only reacts to density deviations from the set point immediately downstream of its own merge, the earliest and strongest metering action is applied to on-ramp~3, which feeds the already heavily loaded link~4, with its queue reaching almost $700~\si{veh}$ in Fig.~\ref{fig:results_ramp_metering}(h). Through coordination, METALINE additionally starts metering on-ramp~2 earlier on, balancing the storage of vehicles more evenly between the ramps, as indicated by Fig.~\ref{fig:results_ramp_metering}(g), thereby leveraging the capacity downstream of on-ramp~3 more efficiently. The last on-ramp queue then clears about $10~\si{min}$ earlier than in the uncoordinated case, reducing the time spent in virtual queues from $520.8$ to $408.0~\si{veh.h}$ at a practically unchanged VHT. \par

In order to improve the realism of the discussed results, ALINEA is additionally evaluated with either a maximum on-ramp queue length of $N_m^{\max} = 90~\si{veh}$, corresponding to a fully jammed single-lane on-ramp of $500~\si{m}$, or an increased controller update interval of $T_c = 60~\si{s}$. As soon as the on-ramp queues reach their limit, the queue control term in Eq.~\eqref{eq:queue_control} goes into effect and holds them steady at $N_m^{\max}$ during peak demand, as visible in Fig.~\ref{fig:results_ramp_metering}(f)--(h). Although excess vehicles now enter the mainline, re-introducing congestion as shown in Fig.~\ref{fig:results_ramp_metering}(d) and~(e), the TTS is still reduced by $8.0~\%$. Longer control intervals, on the other hand, typically lower the responsiveness of the metering approach, but the results in Table~\ref{tab:results_ramp_metering} show that, in this scenario with a mostly steady demand profile, retuning the gain to $K_I' = 30$ nonetheless allows recovering the full improvement in TTS. \par

%% file: tables/results_ramp_metering.tex
\fontsize{10.5}{12.6}\selectfont
\setlength{\tabcolsep}{4pt}
\begin{tabular}{@{}l c c c c c c c c@{}}
\toprule
 & \multicolumn{2}{c}{TTS} & VHT & Queue & $\bar v$ & $\max \rho$ & \multicolumn{2}{c}{$\max N_m$ (veh)} \\
\cmidrule(lr){2-3}\cmidrule(l){8-9}
Variant & (veh\,h) & (\%) & (veh\,h) & (veh\,h) & (km/h) & (veh/km/lane) & ramps & origin \\
\midrule
no control & 920.8 & -- & 799.9 & 120.9 & 20.8 & 165.1 & 3.4 & 338.6 \\
ALINEA & 742.5 & $-19.4$ & 221.7 & 520.8 & 75.2 & 36.4 & 693.1 & 0.0 \\
\quad with $N_m^{\max}$ & 846.7 & $-8.0$ & 648.6 & 198.1 & 25.7 & 160.0 & 90.0 & 63.9 \\
\quad with $T_c$, $K_I' = 5$ & 811.7 & $-11.8$ & 222.3 & 589.4 & 75.0 & 39.6 & 674.5 & 0.0 \\
\quad with $T_c$, $K_I' = 30$\textsuperscript{a} & 740.9 & $-19.5$ & 221.9 & 519.0 & 75.1 & 37.0 & 692.2 & 0.0 \\
METALINE & 630.2 & $-31.6$ & 222.2 & 408.0 & 75.0 & 38.0 & 407.4 & 0.0 \\
\bottomrule
\multicolumn{9}{@{}l}{\footnotesize \textsuperscript{a}gain retuned for $T_c = 60$\,s} \\
\end{tabular}

%% file: chapters/results/calibration.tex
\subsection{Calibration}
\label{sec:results_calibration}

The calibration process introduced in Section~\ref{sec:macroscopic_model_calibration} is applied to synthetic measurements generated by METANET simulations of Scenario~1 with the ground-truth parameters in Section~\ref{sec:results_setup}. The involvement of both an on-ramp and a lane drop ensures that all model parameters affect the dynamics, which is a prerequisite for identifiability. Besides the uncontrolled case, a variant with ALINEA ramp metering is considered (configured as in Section~\ref{sec:results_ramp_metering}), where the inputs~$\boldsymbol{u}(k)$ in Eqs.~\eqref{eq:multi_step_prediction} are computed by the controller from the predicted states. Separate calibration runs are performed with the exact measurements, noisy versions thereof, as well as the noisy measurements combined with a regularisation weight of $\lambda = 0.1$. Noise is introduced as a realisation of additional Gaussian perturbations with standard deviations of $7.5~\%$, $15~\%$, and $7.5~\%$ of the network-wide mean flow, density, and speed, respectively. All runs use a single start from the default values listed in Table~\ref{tab:results_calibration}, one global exponent~$\alpha$, windows of $w = 30$ steps with a stride of $s = 15$, and at most $200$~function evaluations, while the window-initial states are smoothed with $n_a = 5$ for noisy datasets ($n_a = 1$ otherwise). \par

\begin{table}[htb]
    \centering
    \input{tables/results_calibration.tex}
    \caption{Estimated METANET parameters for Scenario~1 without and with ALINEA, based on exact and noisy measurements, the latter also with regularisation, including the number of function evaluations and the relative errors with respect to the true values in~\% (in parentheses).}
    \label{tab:results_calibration}
\end{table}

\begin{figure}[htb]
    \centering
    \includegraphics[page=1,width=\textwidth]{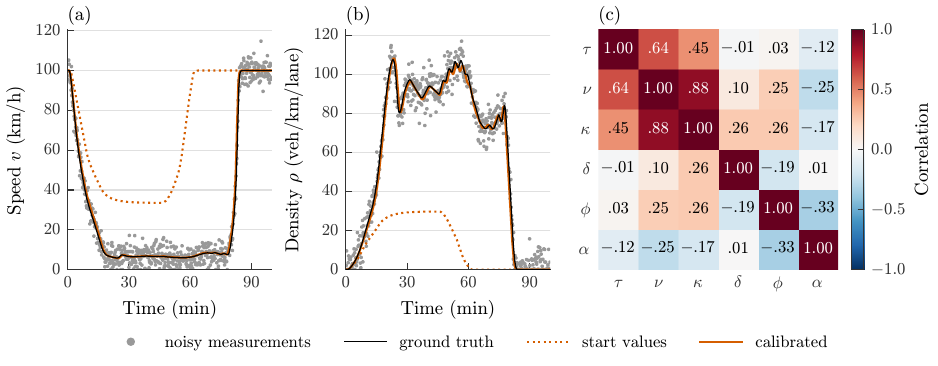}\\
    \caption{Calibration results for Scenario~1 without ramp metering using METANET, based on noisy measurements without regularisation. (a), (b) Speed and density trajectories in the last cell of link~2. (c) Model parameter correlation matrix.}
    \label{fig:results_calibration}
\end{figure}

Table~\ref{tab:results_calibration} reports the calibration results, showing that all parameters are recovered exactly from the noise-free data both with and without ramp metering. For noisy measurements without control, the estimates of~$\tau$, $\nu$, and~$\alpha$ remain close to their true values, while $\phi$ deviates by $11.1~\%$, and $\kappa$ and~$\delta$ by about $25~\%$. The correlation matrix in Fig.~\ref{fig:results_calibration}(c), approximated from the residual Jacobian at the solution, indicates strong correlations among~$\tau$, $\nu$, and~$\kappa$, which jointly determine the anticipation term in Eq.~\eqref{eq:metanet_speed_update}. Regularisation towards the start values does not improve the performance either. With ALINEA, the largest error drops below $10~\%$, which may indicate more informative system trajectories. \par

Fig.~\ref{fig:results_calibration}(a) and~(b) enable a visual comparison of the noisy speed and density measurements, the underlying ground-truth trajectories, and the outputs of the model calibrated on the measurements. Despite deviations in individual parameters, the calibrated simulation closely tracks the ground-truth dynamics over the entire horizon, since the outputs can become nearly invariant along an approximate nullspace of the residual Jacobian. \par

%% file: tables/results_calibration.tex
\fontsize{10.5}{12.6}\selectfont
\begin{tabular}{@{}l c c c c c c c@{}}
\toprule
 & $\tau$ & $\nu$ & $\kappa$ & $\delta$ & $\phi$ & $\alpha$ & Evaluations \\
Data & (s) & (km$^2$/h) & (veh/km/lane) &  &  &  &  \\
\midrule
true values & 22.00 & 15.00 & 10.00 & 1.4000 & 10.00 & 2.000 &  \\
start values & 18.00 & 60.00 & 40.00 & 0.0122 & 2.98 & 1.636 &  \\
\midrule
\multicolumn{8}{@{}l}{\textit{Scenario 1}} \\
\quad exact & 22.00 & 15.00 & 10.00 & 1.4000 & 10.00 & 2.000 & 18 \\
 & {\footnotesize(0.0)} & {\footnotesize(0.0)} & {\footnotesize(0.0)} & {\footnotesize(0.0)} & {\footnotesize(0.0)} & {\footnotesize(0.0)} &  \\[2pt]
\quad noisy & 22.59 & 14.28 & 7.60 & 1.0434 & 8.89 & 1.988 & 25 \\
 & {\footnotesize(2.7)} & {\footnotesize(4.8)} & {\footnotesize(24.0)} & {\footnotesize(25.5)} & {\footnotesize(11.1)} & {\footnotesize(0.6)} &  \\[2pt]
\quad noisy, $\lambda = 0.1$ & 22.60 & 14.28 & 7.59 & 1.0072 & 8.90 & 1.988 & 25 \\
 & {\footnotesize(2.7)} & {\footnotesize(4.8)} & {\footnotesize(24.1)} & {\footnotesize(28.1)} & {\footnotesize(11.0)} & {\footnotesize(0.6)} &  \\[2pt]
\midrule
\multicolumn{8}{@{}l}{\textit{Scenario 1 with ALINEA}} \\
\quad exact & 22.00 & 15.00 & 10.00 & 1.4000 & 10.00 & 2.000 & 12 \\
 & {\footnotesize(0.0)} & {\footnotesize(0.0)} & {\footnotesize(0.0)} & {\footnotesize(0.0)} & {\footnotesize(0.0)} & {\footnotesize(0.0)} &  \\[2pt]
\quad noisy & 23.67 & 16.04 & 9.53 & 1.3059 & 9.06 & 2.066 & 12 \\
 & {\footnotesize(7.6)} & {\footnotesize(6.9)} & {\footnotesize(4.7)} & {\footnotesize(6.7)} & {\footnotesize(9.4)} & {\footnotesize(3.3)} &  \\[2pt]
\quad noisy, $\lambda = 0.1$ & 23.75 & 16.03 & 9.38 & 1.2654 & 9.03 & 2.067 & 10 \\
 & {\footnotesize(8.0)} & {\footnotesize(6.9)} & {\footnotesize(6.2)} & {\footnotesize(9.6)} & {\footnotesize(9.7)} & {\footnotesize(3.4)} &  \\[2pt]
\bottomrule
\end{tabular}

%% file: chapters/conclusion.tex
\section{Conclusion}


This paper presented \texttt{traffic-flow-models}, an open-source simulation framework that implements CTM and METANET on a single highway network representation with shared inputs and provides interfaces for generic ramp metering controllers as well as regularised sliding-window calibration. The functionalities of the library were then used to illustrate the structural differences between the two macroscopic traffic models, as well as the effectiveness of ramp metering approaches such as ALINEA and METALINE in reducing travel times. Finally, the use of the framework for model calibration with and without a connected ALINEA controller showcased how the general interfaces and the high computational efficiency, with full simulation runs taking less than a second, support repeated dynamics evaluations required for parameter estimation. \par

For future development, the library could be extended in terms of supported models, representable network features, controllers, and alternative calibration methods. Apart from its direct use for simulation studies, the representation of the model dynamics as a single symbolic non-linear function could facilitate the integration of macroscopic models into other software modules to speed up, for example, the otherwise manual tuning of controller parameters later deployed in microsimulations for detailed evaluation. Additionally, owing to the short update execution times, the representation is well suited for computationally expensive optimisation formulations or training environments for reinforcement learning. Together, such developments could establish the library as an open benchmarking platform for macroscopic traffic research. \par